\newcommand{\paperstyle}{%
  \IfFileExists{icml2026.sty}{\usepackage{icml2026}}{\usepackage{portbench-preview-icml2026}}}
\newcommand{\paperbibliography}{%
  \IfFileExists{iclr2027_conference.bib}{\bibliography{iclr2027_conference}}{\bibliography{portbench-preview-iclr2027_conference}}%
  \IfFileExists{icml2026.bst}{\bibliographystyle{icml2026}}{\bibliographystyle{portbench-preview-icml2026}}}
\documentclass{article}
\usepackage[T1]{fontenc}
\usepackage{microtype}
\usepackage{graphicx}
\usepackage{booktabs}
\usepackage{hyperref}
\PassOptionsToPackage{preprint}{icml2026}
\PassOptionsToPackage{preprint}{portbench-preview-icml2026}
\paperstyle
\hypersetup{pdfsubject={PortBench preprint: CPU-to-GPU efficiency benchmark}}
\usepackage{amsmath,amssymb}
\usepackage{longtable,tabularx}
\usepackage{placeins,refcount,zref-savepos}
\usepackage{pifont,xspace}
\usepackage{tikz}
\usetikzlibrary{arrows.meta,positioning,calc}
\usepackage{pgfplots}
\pgfplotsset{compat=1.18}

\newcommand{\bench}{\textsc{PortBench}\xspace}

\newcommand{\pbcheckmainpages}{%
  \typeout{PortBench body endpoint: current=\thepage, saved page=\getpagerefnumber{pb:mainend}, x=\zposx{pb:mainendpos}sp, y=\zposy{pb:mainendpos}sp.}%
  \ifnum\getpagerefnumber{pb:mainend}=0\relax
    \PackageWarningNoLine{PortBench}{Body endpoint unresolved; rerun LaTeX}%
  \else
    \ifnum\getpagerefnumber{pb:mainend}=8\relax
      \ifdim\zposx{pb:mainendpos}sp<.5\paperwidth
        \PackageWarningNoLine{PortBench}{Check body occupancy: conclusion is not in page 8's right column}%
      \else
        \ifdim\zposy{pb:mainendpos}sp>105pt
          \PackageWarningNoLine{PortBench}{Check body occupancy: conclusion does not reach the bottom of page 8}%
        \fi
      \fi
    \else
      \PackageWarningNoLine{PortBench}{Body ends on page \getpagerefnumber{pb:mainend}; target is eight full pages}%
    \fi
  \fi}
\InputIfFileExists{generated/stats.tex}{}{\input{portbench-preview-generated-stats.tex}}
\icmltitlerunning{PortBench: Correctness and Speed in CPU-to-GPU Code Generation}
\begin{document}
\twocolumn[
\icmltitle{PortBench: Measuring the Gap Between Correctness and Speed\\
in CPU-to-GPU Code Generation}
\begin{icmlauthorlist}
\icmlauthor{Mingzhe Du}{nus,ntu}
\icmlauthor{Anh Tuan Luu}{ntu,vin}
\icmlauthor{Dong Huang}{nus}
\icmlauthor{See-Kiong Ng}{nus}
\end{icmlauthorlist}
{\centering\footnotesize\ttfamily
\{mingzhe,dhuang,seekiong\}@nus.edu.sg, anhtuan.luu@ntu.edu.sg\par}
\icmlaffiliation{nus}{National University of Singapore}
\icmlaffiliation{ntu}{Nanyang Technological University}
\icmlaffiliation{vin}{CAIR, VinUniversity}
\icmlcorrespondingauthor{Mingzhe Du}{mingzhe@nus.edu.sg}
\icmlkeywords{Code generation, coding agents, GPU programming, benchmarks}
\vskip 0.3in
]
\printAffiliationsAndNotice{}

\begin{abstract}
Correctness alone does not guarantee an efficient GPU implementation. We introduce \bench, an efficiency benchmark of 258 CPU-to-GPU porting tasks across 16 categories, with hidden-input checks and paired H100 timing against fixed direct GPU references. We evaluate seven model--agent configurations without target-GPU feedback during generation. The most accurate configuration achieves 96.5\% correctness but exceeds the reference by $10\times$ on only 38.4\% of tasks; across all configurations, 111 tasks have a correct observed port but no tenfold improvement. Generation time and API-equivalent cost produce different Pareto frontiers, revealing tradeoffs hidden by performance rankings alone. Category-level analysis identifies gaps in simulation, physics, earth science, and data systems, providing concrete workloads for improving GPU~efficiency.
\end{abstract}

\InputIfFileExists{sections/01_intro}{}{\input{portbench-preview-sections-01_intro.tex}}
\InputIfFileExists{sections/02_related}{}{\input{portbench-preview-sections-02_related.tex}}
\InputIfFileExists{sections/03_benchmark}{}{\input{portbench-preview-sections-03_benchmark.tex}}
\InputIfFileExists{sections/04_protocol}{}{\input{portbench-preview-sections-04_protocol.tex}}
\InputIfFileExists{sections/05_experiments}{}{\input{portbench-preview-sections-05_experiments.tex}}
\InputIfFileExists{sections/06_conclusion}{}{\input{portbench-preview-sections-06_conclusion.tex}}
\pbcheckmainpages
\InputIfFileExists{sections/statements}{}{\input{portbench-preview-sections-statements.tex}}
\paperbibliography

\clearpage
\appendix
\onecolumn
\InputIfFileExists{sections/appendix}{}{\input{portbench-preview-sections-appendix.tex}}
\end{document}